\documentclass[journal]{IEEEtran}

\usepackage{amsmath,amssymb,amsfonts}
\usepackage{graphicx}
\usepackage{booktabs}
\usepackage{multirow}
\usepackage{textcomp}
\usepackage{xcolor}
\usepackage{cite}
\usepackage[hidelinks]{hyperref}

\begin{document}
\bstctlcite{IEEEexample:BSTcontrol}

\title{Adaptive Molecular Communication Receivers With Electrically Tunable DNA Receptors}

\author{Berke~Sevindik, Eren~Akyol, and Murat~Kuscu,~\IEEEmembership{Senior Member,~IEEE}%
\thanks{This work has been submitted to the IEEE for possible publication. Copyright may be transferred without notice, after which this version may no longer be accessible.}%
\thanks{An earlier version of the static electrostatic receptor rate model in Section~\ref{sec:model:kin} was reported in~\cite{sevindik2026}. This work was supported by the Scientific and Technological Research Council of Turkey (TUBITAK) under Grant \#123E516 and Grant \#123C592. \textit{(Corresponding author: Murat Kuscu.)}}%
\thanks{The authors are with the Nano/Bio/Physical Information and Communications Laboratory (CALICO Lab), and the Center for neXt-generation Communications, Department of Electrical and Electronics Engineering, Koc University, Istanbul 34450, Turkey (e-mail: \{bsevindik20, eakyol22, mkuscu\}@ku.edu.tr).}%
}

\markboth{}%
{SEVINDIK \MakeLowercase{\textit{et al.}}: ADAPTIVE MC RECEIVERS WITH ELECTRICALLY TUNABLE DNA RECEPTORS}

\maketitle

\begin{abstract}
Molecular communications (MC) is a bio-inspired communication method based on using molecules to encode, transmit, and receive information. In practice, MC channel conditions and transmission parameters are time-varying, whereas MC receivers, particularly those based on biosensors, typically employ ligand receptors with fixed binding affinity and kinetics for a single operating condition. Consequently, as received concentrations and intersymbol interference (ISI) vary, fixed receptors can be driven into saturation or low-sensitivity regimes and remain occupied across consecutive symbols due to slow unbinding. In this paper, we investigate a biosensor-based realization of the receptor-tuning adaptive receiver (RTAR) with single-stranded DNA receptors (probes) immobilized on a gold electrode, where receptor affinity and hybridization kinetics are modulated by the electrode potential. We develop an analytical model coupling advection-diffusion transport, non-equilibrium binding, and double-layer electrostatics, and derive the receptor dissociation constant that centers the dynamic range on received concentrations, the required electrode potential, and the bit error rate (BER). For demonstration, we consider run-time reductions in flow velocity and symbol interval, validating the model via particle-based stochastic simulations. In both cases, RTAR roughly halves the BER in threshold-based detection, while reducing it by up to an order of magnitude when detection is supported by decision feedback.
\end{abstract}


\section{Introduction}
\label{sec:intro}

\IEEEPARstart{I}{nternet} of Bio-Nano Things (IoBNT) is an emerging paradigm built upon heterogeneous networks of biological and artificial devices, promising novel applications such as continuous intrabody health monitoring and targeted drug delivery~\cite{akyildiz2015,kuscu2021iobnt}. Bio-inspired molecular communications (MC), in which chemical molecules rather than electromagnetic waves serve as information carriers, has emerged as the main communication method for enabling IoBNT systems~\cite{akan2017}. Reliable operation in physiological environments requires MC transceivers to cope with stochastic, nonlinear, and time-varying transport and signaling dynamics~\cite{jamali2019,kuscu2019survey}. For practical MC receivers that detect information molecules, i.e., ligands, through reversible surface binding~\cite{pierobon2011,ahmadzadeh2016}, detection reliability depends directly on how well the receptor binding properties match the prevailing channel and signaling conditions~\cite{kuscu2026}.

\begin{figure*}[t]
    \centering
    \includegraphics[width=0.98\textwidth]{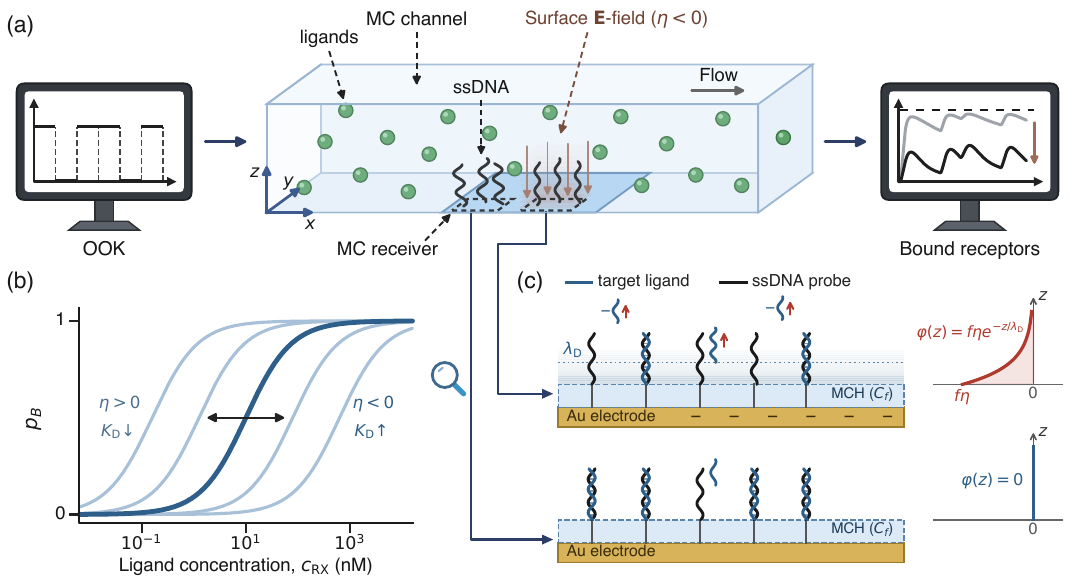}
    \caption{Concept of an electrically tunable DNA-based MC receiver. (a) Binary OOK transmissions release pulses of complementary ssDNA ligands into a microfluidic channel flowing over an ssDNA-functionalized gold microelectrode. Without adaptation, residual ligands and slow unbinding drive the bound-receptor count $B(t)$ toward saturation under high ISI (gray trace), whereas a negative electrode potential modulates hybridization kinetics via a localized surface electric field ($\eta < 0$) to restore symbol separability (black trace). Dashed floor regions denote unbiased ($\eta = 0$, left) and negatively biased ($\eta < 0$, right) states. (b) Conceptual equilibrium isotherms $p_B = c_{\mathrm{RX}}/(c_{\mathrm{RX}} + K_{\mathrm{D}})$ showing dynamic-range translation via voltage-controlled $K_{\mathrm{D}}$ tuning, with the voltage dependence in $1\times$ PBS quantified in Fig.~\ref{fig:kin}. (c) Electrostatic mechanism in Section~\ref{sec:model:kin}. In the top panel, a negative bias ($\eta < 0$, RTAR) across the gold electrode and 6-mercapto-1-hexanol (MCH) film ($C_f$) produces a screened potential $\varphi(z) = f\eta e^{-z/\lambda_{\mathrm{D}}}$ over the Debye length $\lambda_{\mathrm{D}}$, which repels the anionic target strands (red arrows), accelerates unbinding ($k_{\mathrm{off}}\uparrow$), and raises $K_{\mathrm{D}}$. The bottom panel shows zero bias ($\eta = 0$, NAR) with the baseline $k_{\mathrm{off}}^{0}$ and $K_{\mathrm{D}}^{0}$.}
    \label{fig:system}
\end{figure*}

In receptor-based MC receivers, external ligand concentration variations are transduced into changes in the fraction of bound receptors through reversible ligand-receptor binding. At chemical equilibrium, the bound fraction follows the Langmuir isotherm, which exhibits a finite dynamic range centered around the dissociation constant $K_{\mathrm{D}}$ as a measure of binding affinity~\cite{vallee2012,kuscu2026}, as shown in Fig.~\ref{fig:system}(b). Receptors with a lower $K_{\mathrm{D}}$ sense lower concentrations at the expense of earlier saturation. Affinity alone, however, does not determine how rapidly receptor occupancy responds to time-varying concentrations. The binding relaxation time is governed by the individual association and dissociation rates, $k_{\mathrm{on}}$ and $k_{\mathrm{off}}$, where $K_{\mathrm{D}} = k_{\mathrm{off}}/k_{\mathrm{on}}$. Living cells routinely adapt the sensitivity of their receptors in dynamic environments~\cite{tu2018}. Bacteria, for example, adjust chemoreceptor sensitivity via enzymatic methylation to track background concentration shifts over orders of magnitude~\cite{mello2007}. Inspired by such biological adaptation mechanisms, engineered MC receivers can be designed to adjust the binding properties of their receptors during operation~\cite{ricci2016,kuscu2026}.

In engineered biosensor-based MC receivers, such as field-effect transistor (BioFET) and electrochemical sensors, receptors are immobilized on a solid transducer exposed to a fluidic channel, e.g., a blood vessel in intrabody applications or a microfluidic channel in lab-on-a-chip systems~\cite{kuscu2016sensors,kuscu2021,abdali2024}. In concentration-encoded MC, information symbols are transmitted by releasing pulses of messenger molecules into the fluidic channel at successive symbol intervals. As these molecular pulses propagate via diffusion and bulk flow, their temporal profile at the receiver is shaped by the flow velocity, molecular diffusivity, and transmitter-receiver distance, whereas the spacing between consecutive releases is set by the symbol interval~\cite{bicen2013,noel2014flow}. During operation, both channel conditions and transmission parameters can vary over time. If received concentrations drop, e.g., under faster flow or reduced release counts, low-affinity receptors lose sensitivity. Conversely, when the transmitter shortens the symbol interval to increase the data rate, or when the carrier flow slows down due to vascular fluctuations or pressure variations in fluidic networks, residual ligands accumulate in the channel and make intersymbol interference (ISI) more pronounced~\cite{tepekule2015isi,gursoy2022towards}. With fixed receptor properties, severe ISI degrades detection in two ways. First, the higher background concentration drives high-affinity receptors toward saturation, reducing the separation between the bound-receptor levels corresponding to bit-0 and bit-1 transmissions~\cite{kuscu2018ml,lotter2021}. Second, when ligand unbinding is slow relative to the symbol rate, receptors remain occupied across consecutive symbol intervals, adding an intrinsic receptor memory to the transport memory of the MC channel~\cite{kuscu2021,zheng2026}.

Existing ISI mitigation methods in MC have mainly focused on transmitter adjustments, channel clearance, or post-transduction processing while treating receptor kinetics as fixed~\cite{kuscu2019survey,gursoy2022towards}. Examples include adaptive transmit power or rate control~\cite{tepekule2015isi,movahednasab2016}, enzymatic ligand degradation in the channel~\cite{noel2014enzymes}, and receiver-side schemes such as adaptive thresholding~\cite{damrath2016}, decision-feedback equalization~\cite{tepekule2015isi}, maximum-likelihood detection~\cite{kuscu2018ml}, impulse-response tracking~\cite{chang2018adaptive}, and data-driven detectors~\cite{huang2021,gomez2026communicating,bilge2026}. However, post-transduction signal processing remains fundamentally limited when front-end receptor saturation and receptor-induced temporal memory reduce the separation between the transduced bit-0 and bit-1 symbol levels prior to transducer readout noise.

In~\cite{kuscu2026}, we proposed the receptor-tuning adaptive receiver (RTAR) and showed at chemical equilibrium that setting $K_{\mathrm{D}}$ to the geometric mean of the expected bit-0 and bit-1 received ligand concentrations maximizes inter-level occupancy separation and mitigates ISI, co-channel interference, and enzymatic drift. Implementing RTAR physically requires an externally controllable recognition interface and a non-equilibrium kinetic model. Thiolated single-stranded DNA (ssDNA) receptors, commonly referred to as probes in DNA biosensors, immobilized on gold electrodes provide a well-established platform, where applied potentials have been used to control surface hybridization and denaturation~\cite{sosnowski1997,heaton2001}, modulate DNA conformations~\cite{rant2004,kaiser2010}, and enable switchable biosensing~\cite{rant2007}, with double-layer electrostatics governing surface affinity~\cite{wongmelosh2010}. Moreover, in electrochemical and electrolyte-gated BioFET DNA sensors, the gold electrode, reference electrode, and bias circuitry are already present for signal readout, allowing kinetic tuning directly through a DC bias offset on the existing readout interface. Extending our preliminary static rate model in~\cite{sevindik2026}, which considered neither time-varying microfluidic transport nor symbol detection and spatial stochastic validation, we formulate and validate a microfluidic DNA-electrode RTAR system and discuss the stability of the self-assembled monolayer (SAM) at the required operating potentials.

In this paper, we relate the potential of an ssDNA-functionalized gold electrode in closed form to $k_{\mathrm{on}}(\eta)$, $k_{\mathrm{off}}(\eta)$, and $K_{\mathrm{D}}(\eta)$, and show that a negative electrode potential increases $K_{\mathrm{D}}$ mainly by accelerating unbinding while leaving $k_{\mathrm{on}}$ nearly unchanged. We couple this kinetic model with a microfluidic advection-diffusion MC channel undergoing run-time reductions in flow velocity or symbol interval, and derive the receptor dissociation constant matched to each condition, the electrode potential that realizes it, and semi-analytical BER expressions for memoryless threshold-based and decision-directed 1-tap decision-feedback detection. We then analyze how receptor memory, sampling delay, and readout noise jointly govern detection, and validate the framework through three-dimensional (3D) particle-based stochastic simulations in Smoldyn~\cite{andrews2017}. In both scenarios, receptor tuning removes the deterministic error floor of the non-adaptive receiver under end-of-interval sampling and roughly halves the BER in threshold-based detection, with larger reductions when detection is supported by 1-tap decision feedback or by peak-aligned sampling under modeled readout noise.

The remainder of this paper is organized as follows. In Section~\ref{sec:model}, we present the coupled channel, receptor binding, detection, and electrostatic kinetic models. The performance of the receiver is evaluated in Section~\ref{sec:results}, and conclusions are given in Section~\ref{sec:conclusion}.

\section{Channel and Receiver Model}
\label{sec:model}

\subsection{System Model}
\label{sec:model:sys}

We consider a straight microfluidic MC channel of rectangular cross section with width $W$, height $H$, and area $A_{\mathrm{ch}} = WH$, carrying fluid flow along the $x$-axis at velocity $v$ (Fig.~\ref{fig:system}(a)). A planar gold microelectrode of axial length $L_R$ spans the channel floor ($A = L_R W$) at distance $d$ downstream of the transmitter ($x = 0$), functionalized with $N_R$ thiolated ssDNA probes of length $N$ nucleotides co-immobilized within a 6-mercapto-1-hexanol (MCH) SAM. This mixed ssDNA/MCH monolayer on gold is a standard recognition architecture in electrochemical and BioFET nucleic-acid sensors, where the short MCH spacer passivates bare gold sites against nonspecific DNA adsorption and promotes an upright, accessible probe orientation~\cite{peterson2001,campuzano2011}. Complementary ssDNA ligands diffuse with coefficient $D$ and hybridize reversibly with the surface probes in $1\times$ phosphate-buffered saline (PBS, ionic strength $I = 0.16$~M) at $T = 25~^{\circ}$C. An electrode potential $\eta$, referenced to the potential of zero charge (PZC) of the functionalized surface, is applied to modulate $k_{\mathrm{on}}(\eta)$ and $k_{\mathrm{off}}(\eta)$. Default parameter values are listed in Table~\ref{tab:params}.

The transmitter employs binary on-off keying (OOK) modulation to convey independent and equiprobable information bits $b_k \in \{0,1\}$. At the start of the $k$th symbol interval, $t_k = (k-1)T_s$, the transmitter releases $N_k = N_1$ ligands uniformly across $A_{\mathrm{ch}}$ at $x = 0$ for $b_k = 1$, and releases no molecules ($N_k = N_0 = 0$) for $b_k = 0$. At symbol index $k_{\mathrm{sw}}$ (time $t_{\mathrm{sw}}$), the system transitions once from a low-ISI initial regime (R1) to a high-ISI post-change regime (R2) under two demonstration scenarios. In the \textit{shorter-$T_s$} scenario, $T_s$ decreases from $100$~s to $50$~s at $v = 5~\mu$m/s. In the \textit{lower-$v$} scenario, $v$ decreases from $6~\mu$m/s to $4~\mu$m/s at $T_s = 60$~s. At zero bias ($\eta = 0$), the baseline receptor dissociation constant $K_{\mathrm{D}}^{0}$ is selected to match R1 by equating it to the geometric mean of the expected bit-0 and bit-1 received concentrations in R1, as formalized in Section~\ref{sec:model:conc}. Both the non-adaptive receiver (NAR) and RTAR operate at $\eta = 0$ prior to $t_{\mathrm{sw}}$. After $t_{\mathrm{sw}}$, NAR maintains $\eta = 0$, whereas RTAR switches its potential to $\eta_{\mathrm{R2}}$ such that $K_{\mathrm{D}}(\eta_{\mathrm{R2}})$ matches the post-change concentration levels in R2.

\begin{figure}[t]
\centering
\includegraphics[width=0.88\columnwidth]{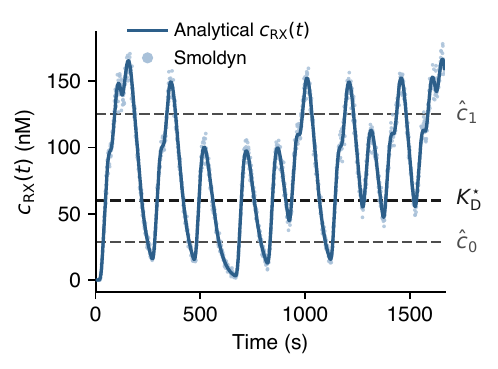}
\caption{Validation of the analytical model for the ligand concentration at the receiver against Smoldyn. Analytical $c_{\mathrm{RX}}(t)$ from \eqref{eq:cir} and \eqref{eq:crx} (solid line) versus Smoldyn simulation (markers, particle counts converted to equivalent nM) for the same bitstream and channel parameters ($v = 4~\mu$m/s, $D = 125~\mu\text{m}^2/\text{s}$, $T_s = 50$~s, $d = 300~\mu$m), a setting with more ISI ($\rho \approx 30\%$) than either R2 regime in Table~\ref{tab:params}. Dashed lines show the asymptotic levels $\hat{c}_0$ and $\hat{c}_1$ from \eqref{eq:levels} and $K_{\mathrm{D}}^{\star}$ from \eqref{eq:kdstar}.}
\label{fig:conc}
\end{figure}

Our model relies on four assumptions:
\begin{enumerate}
\renewcommand{\labelenumi}{(A\theenumi)}
\item \textit{One-dimensional advection-diffusion:} The cross-sectionally averaged concentration $c(x,t)$ follows 1D advection-diffusion along an unbounded $x$-axis. Cross-sectional uniformity holds under uniform planar release and uniform axial flow, as in our simulations. Taylor-Aris dispersion~\cite{aris1956,chatwin1982}, which would increase the longitudinal diffusivity by less than $2\%$ at the flow velocities considered here, is neglected.
\item \textit{Uniform and reaction-limited reception:} Because the axial spread of an arriving pulse is about three times the electrode length $L_R$, all probes are exposed to the same concentration $c_{\mathrm{RX}}(t) = c(d,t)$. With probe density $\sigma = N_R/A$, binding is reaction-limited, i.e., the Damk\"{o}hler number satisfies $\mathrm{Da} = k_{\mathrm{on}}\sigma H/D \ll 1$, and the probes capture a negligible fraction of the passing ligands, so that ligand depletion is neglected~\cite{squires2008}.
\item \textit{Independent receptor binding:} The probe density $\sigma$ is several orders of magnitude below the densities at which steric and electrostatic crowding slow hybridization~\cite{peterson2001}. The probes therefore bind independently with dilute-limit kinetics.
\item \textit{Ideal synchronization and channel-state knowledge:} The receiver is synchronized with the symbol intervals and has knowledge of $t_{\mathrm{sw}}$ and the R2 parameters to isolate physical tuning gains from estimation errors. Upon a step in $\eta$, the double-layer potential and rate constants update instantaneously relative to $T_s$, given microsecond to millisecond double-layer charging and DNA electro-response~\cite{rant2004,rant2007}.
\end{enumerate}

\subsection{Received Ligand Concentration}
\label{sec:model:conc}

Under (A1), $c(x,t)$ satisfies the one-dimensional advection-diffusion equation
\begin{equation}
\frac{\partial c(x,t)}{\partial t} + v\,\frac{\partial c(x,t)}{\partial x} = D\,\frac{\partial^{2} c(x,t)}{\partial x^{2}},
\label{eq:ad}
\end{equation}
which yields the single-molecule channel impulse response (CIR) at $x = d$ for an impulsive release at $t = 0$ as~\cite{abdali2024}
\begin{equation}
h(t) = \frac{1}{A_{\mathrm{ch}}\sqrt{4\pi D t}}\exp\!\left(-\frac{(d - vt)^{2}}{4Dt}\right), \qquad t > 0,
\label{eq:cir}
\end{equation}
with $h(t) = 0$ for $t \le 0$. Under (A2), the received concentration follows by superposition as
\begin{equation}
c_{\mathrm{RX}}(t) = \sum_{k \ge 1} N_k\, h_k(t),
\label{eq:crx}
\end{equation}
where $h_k(t) = h(t - t_k)$ under constant flow velocity. Whereas shortening $T_s$ modifies only the emission times $\{t_k\}$, a decrease in flow velocity from $v_{\mathrm{R1}}$ to $v_{\mathrm{R2}}$ at $t_{\mathrm{sw}}$ also slows down ligand pulses released before $t_{\mathrm{sw}}$ that are still propagating through the channel. Under uniform flow, a pulse released at $t_k < t_{\mathrm{sw}}$ remains Gaussian for $t > t_{\mathrm{sw}}$ with mean axial position $X_k(t) = v_{\mathrm{R1}}(t_{\mathrm{sw}} - t_k) + v_{\mathrm{R2}}(t - t_{\mathrm{sw}})$, and its concentration contribution at $x = d$ takes the form
\begin{equation}
h_k(t) = \frac{1}{A_{\mathrm{ch}}\sqrt{4\pi D (t - t_k)}}\exp\!\left(-\frac{\bigl(d - X_k(t)\bigr)^{2}}{4D(t - t_k)}\right).
\label{eq:hswitch}
\end{equation}

\begin{table}[t]
\caption{System, Biophysics, and Scenario Parameters}
\label{tab:params}
\centering
\footnotesize
\setlength{\tabcolsep}{3.6pt}
\begin{tabular}{@{}lcc@{}}
\toprule
Parameter & Symbol & Value\\
\midrule
Channel width, height & $W$, $H$ & $50$, $20~\mu$m\\
Transmitter-receiver distance & $d$ & $300~\mu$m\\
Ligand diffusion coefficient & $D$ & $125~\mu\text{m}^{2}$/s\\
Ligands per bit-1, bit-0 & $N_1$, $N_0$ & $1.95\times 10^{7}$, $0$\\
Electrode length, receptor count & $L_R$, $N_R$ & $40~\mu$m, $300$\\
Probe length, nucleus size & $N$, $n$ & $20$~nt, $3$~bp\\
Baseline association rate & $k_{\mathrm{on}}^{0}$ & $10^{6}~\text{M}^{-1}\text{s}^{-1}$\\
SAM film capacitance & $C_f$ & $10~\mu\text{F}\,\text{cm}^{-2}$\\
Debye length ($1\times$ PBS) & $\lambda_{\mathrm{D}}$ & $0.76$~nm\\
Effective Manning fraction & $f_M$ & $0.55$\\
Duplex bp rise, ssDNA nt rise & $\ell_{\mathrm{bp}}$, $\ell_{\mathrm{nt}}$ & $0.34$, $0.43$~nm\\
Anchor plane offset & $z_0$ & $0.20$~nm\\
\midrule
Scenario ($\text{R1} \to \text{R2}$) & Shorter $T_s$ & Lower $v$\\
\midrule
Flow velocity $v$ ($\mu$m/s) & $5$ & $6 \to 4$\\
Symbol interval $T_s$ (s) & $100 \to 50$ & $60$\\
Peak delay $t_p$ (s) & $55.2$ & $46.6 \to 67.6$\\
Relative ISI level $\rho$ (\%) & $1.2 \to 13.6$ & $2.9 \to 20.6$\\
Level $\hat{c}_0$ (nM) & $1.26 \to 14.7$ & $3.45 \to 19.9$\\
Level $\hat{c}_1$ (nM) & $109 \to 122$ & $121 \to 117$\\
Matched $K_{\mathrm{D}}^{\star}$ (nM) & $11.7 \to 42.4$ & $20.4 \to 48.2$\\
RTAR potential $\eta$ (V) & $0 \to -0.286$ & $0 \to -0.191$\\
RTAR $k_{\mathrm{on}}(\eta)/k_{\mathrm{on}}^{0}$ & $1 \to 0.88$ & $1 \to 0.91$\\
RTAR $k_{\mathrm{off}}(\eta)$ ($\text{s}^{-1}$) & $0.012 \to 0.037$ & $0.020 \to 0.044$\\
NAR $T_s k_{\mathrm{off}}$ & $1.2 \to 0.59$ & $1.2 \to 1.2$\\
RTAR $T_s k_{\mathrm{off}}$ & $1.2 \to 1.9$ & $1.2 \to 2.6$\\
\bottomrule
\end{tabular}
\end{table}

To tune receptor affinity to a stationary operating regime $(v, T_s)$, we determine representative bit-0 and bit-1 concentration levels at the receiver, denoted by $\hat{c}_0$ and $\hat{c}_1$. Following~\cite{kuscu2026}, we evaluate these design levels at the peak delay of the single-pulse response, obtained from $dh(t)/dt = 0$ as
\begin{equation}
t_p = \frac{\sqrt{D^{2} + v^{2}d^{2}} - D}{v^{2}},
\label{eq:tp}
\end{equation}
at which the isolated CIR attains its maximum $h_p = h(t_p)$. Sampling $c_{\mathrm{RX}}(t)$ at this delay after the $k$th emission gives
\begin{align}
c[k] &= c_{\mathrm{RX}}(t_k + t_p) = N_k h_p + c_{\mathrm{ISI}}[k], \label{eq:ck}\\
c_{\mathrm{ISI}}[k] &= \sum_{j=1}^{k-1} N_{k-j}\, h(t_p + jT_s), \label{eq:cisi}
\end{align}
where $c_{\mathrm{ISI}}[k]$ is the cumulative ISI from earlier symbols. Symbols emitted after $t_k$ are neglected, since even for $t_p > T_s$ their ligands have not yet reached the receiver at $t_k + t_p$. For equiprobable bits, the stationary mean of the ISI is
\begin{equation}
\mathrm{E}[c_{\mathrm{ISI}}] = \frac{N_1}{2}\sum_{j=1}^{\infty} h(t_p + jT_s),
\label{eq:eisi}
\end{equation}
which we evaluate in closed form with the Euler-Maclaurin approximation around $t_0 = t_p + T_s$,
\begin{equation}
\sum_{j=1}^{\infty} h(t_p + jT_s) \approx \frac{1}{T_s}\int_{t_0}^{\infty} h(t)\,dt + \frac{h(t_0)}{2}.
\label{eq:emsum}
\end{equation}
Evaluating the integral yields
\begin{equation}
\mathrm{E}[c_{\mathrm{ISI}}] \approx \frac{N_1}{2}\!\left[\frac{\mathrm{erfc}(-\alpha_{-}) + e^{vd/D}\mathrm{erfc}(\alpha_{+})}{2 A_{\mathrm{ch}} v T_s} \!+\! \frac{h(t_0)}{2}\right]\!,
\label{eq:em}
\end{equation}
where $\alpha_{\pm} = (d \pm vt_0)/\sqrt{4Dt_0}$. Compared with the exact sum in \eqref{eq:eisi}, \eqref{eq:em} underestimates the matched dissociation constant defined below by $6\%$ to $16\%$ across the regimes in Table~\ref{tab:params}. This reduces the equilibrium occupancy separation by less than $0.4\%$, because the separation is stationary around its maximum.

We define the asymptotic bit-0 and bit-1 concentration levels as
\begin{equation}
\hat{c}_0 = \mathrm{E}[c_{\mathrm{ISI}}], \qquad \hat{c}_1 = N_1 h_p + \mathrm{E}[c_{\mathrm{ISI}}],
\label{eq:levels}
\end{equation}
and quantify the ISI level of a regime by $\rho = \hat{c}_0 / (N_1 h_p)$. Maximizing the difference between the equilibrium occupancies $c/(c + K_{\mathrm{D}})$ at $c = \hat{c}_1$ and $c = \hat{c}_0$ with respect to $K_{\mathrm{D}}$ yields the receptor dissociation constant that centers the dynamic range on the received concentrations, referred to as the \textit{matched dissociation constant}~\cite{kuscu2026},
\begin{equation}
K_{\mathrm{D}}^{\star} = \sqrt{\hat{c}_0\,\hat{c}_1},
\label{eq:kdstar}
\end{equation}
which centers the $[K_{\mathrm{D}}/9, 9K_{\mathrm{D}}]$ dynamic range over $[\hat{c}_0, \hat{c}_1]$ and places their geometric mean at $p_B = 0.5$. Both R2 transitions increase $\hat{c}_0$ and shift $K_{\mathrm{D}}^{\star}$ upward, while slower flow also lowers $N_1 h_p$, shifting and compressing the bit-0 and bit-1 concentration difference simultaneously (Table~\ref{tab:params}). Fig.~\ref{fig:conc} shows $c_{\mathrm{RX}}(t)$ for a single bit sequence together with $\hat{c}_0$, $\hat{c}_1$, and $K_{\mathrm{D}}^{\star}$.

\subsection{Receptor Binding Dynamics and Detection}
\label{sec:model:occ}

Under (A2) and (A3), each surface receptor transitions independently between unbound and bound states at rates $k_{\mathrm{on}}(t)c_{\mathrm{RX}}(t)$ and $k_{\mathrm{off}}(t)$~\cite{pierobon2011,ahmadzadeh2016}. With $p_B(0) = 0$, the bound-state probability $p_B(t)$ satisfies
\begin{equation}
\frac{dp_B(t)}{dt} = k_{\mathrm{on}}(t)\,c_{\mathrm{RX}}(t)\bigl[1 - p_B(t)\bigr] - k_{\mathrm{off}}(t)\,p_B(t),
\label{eq:ode}
\end{equation}
and the bound-receptor count conditioned on $c_{\mathrm{RX}}(t)$ follows a binomial distribution $B(t) \sim \mathrm{Bin}(N_R, p_B(t))$ with mean $\mathrm{E}[B(t)] = N_R p_B(t)$ and variance $\mathrm{Var}[B(t)] = N_R p_B(t)[1 - p_B(t)]$. At constant concentration $c$, $p_B(t)$ relaxes toward $c/(c + K_{\mathrm{D}})$ with time constant $\tau_B = 1/(k_{\mathrm{on}}c + k_{\mathrm{off}})$. Unlike equilibrium regimes where $T_s \gg \tau_B$~\cite{kuscu2026}, here $\tau_B \to 1/k_{\mathrm{off}}$ during bit-0 intervals is comparable to $T_s$ ($T_s k_{\mathrm{off}} \sim 1$ in Table~\ref{tab:params}). Consequently, bound receptors retain memory across consecutive symbol intervals~\cite{kuscu2021,zheng2026}, and $k_{\mathrm{off}}$ directly governs ISI clearance.

In our baseline synchronous receiver, $B(t)$ is sampled once at the end of each symbol interval, $B[k] = B(t_{k+1})$ ($\delta = 0$), requiring only symbol-interval synchronization. Due to advective-diffusive transit across $d = 300~\mu$m, however, $t_{k+1}$ precedes the R2 occupancy peak of symbol $k$ by roughly $20$~s, while symbol $k+1$ ligands do not arrive in appreciable concentration until about $20$~s after $t_{k+1}$. In Section~\ref{sec:results:ber}, we therefore also analyze delayed sampling $B_{\delta}[k] = B(t_{k+1} + \delta)$ ($\delta \ge 0$), together with noisy transducer observations $Y_{\delta}[k] = B_{\delta}[k] + w_k$ under zero-mean Gaussian readout noise $w_k \sim \mathcal{N}(0, \sigma_{\mathrm{ro}}^{2})$.

For memoryless threshold-based detection ($\hat{b}_k = \mathbb{I}\{Y_{\delta}[k] > \tau\}$, where $\mathbb{I}\{\cdot\}$ is the indicator function), ISI causes the bit-0 count distribution to become bimodal by separating \texttt{00} runs from \texttt{10} transitions, leading a naive midpoint threshold to misclassify \texttt{10} symbols. Under (A4), the BER is obtained by averaging over the equiprobable histories $\mathbf{b}_M$ of the $M$ most recent symbols, which is given as
\begin{multline}
P_e(\tau) = \frac{1}{2^{M}}\sum_{\mathbf{b}_M \in \{0,1\}^{M}} \Bigl[ b_k\,F_{Y}\bigl(\tau,\, p_B(\mathbf{b}_M)\bigr) \\
+ (1 - b_k)\Bigl(1 - F_{Y}\bigl(\tau,\, p_B(\mathbf{b}_M)\bigr)\Bigr) \Bigr],
\label{eq:pe_semi}
\end{multline}
where $p_B(\mathbf{b}_M)$ is the solution of \eqref{eq:ode} at $t_{k+1} + \delta$ for the history $\mathbf{b}_M$, initialized from the stationary mean occupancy over older random bits. We use $M = 10$ for $\delta = 0$ and include $b_{k+1}$ as an additional bit for $\delta > 0$, since older bits change the mean occupancy by less than two receptors. The observation CDF $F_Y(\tau, p)$ is the binomial CDF with parameters $N_R$ and $p$ for $\sigma_{\mathrm{ro}} = 0$, and its convolution with the readout noise for $\sigma_{\mathrm{ro}} > 0$,
\begin{equation}
F_Y(\tau, p) = \sum_{m=0}^{N_R}\binom{N_R}{m}p^{m}(1-p)^{N_R-m}\,\Phi\!\left(\frac{\tau - m}{\sigma_{\mathrm{ro}}}\right),
\label{eq:fy}
\end{equation}
where $\Phi(\cdot)$ is the standard normal CDF. The threshold is optimized separately for each regime and receiver as $\tau^{\star} = \arg\min_{\tau \in \{0,\dots,N_R\}} P_e(\tau)$.

To examine how receptor tuning interacts with low-complexity digital ISI equalization at $\delta = 0$, we also evaluate detection supported by causal one-symbol decision feedback (1-tap DFE)~\cite{tepekule2015isi,kuscu2018ml}, $\hat{b}_k = \mathbb{I}\{B[k] > \tau_{\hat{b}_{k-1}}^{\star}\}$, where $\tau_0^{\star}$ and $\tau_1^{\star}$ minimize the conditional error branches of \eqref{eq:pe_semi} for $b_{k-1} = 0$ and $b_{k-1} = 1$. Because a past error $\hat{b}_{k-1} \ne b_{k-1}$ selects the wrong threshold on symbol $k$, we compute the analytical decision-directed DFE BER from the stationary distribution of the Markov chain over the $2^{M}\times 2$ states $(\mathbf{b}_M, \hat{b}_{k-1})$, capturing error propagation directly.

\subsection{Voltage-Controlled Hybridization Kinetics}
\label{sec:model:kin}

At $\eta = 0$, $K_{\mathrm{D}}^{0} = \exp(\Delta G^{\circ}/RT)$ is governed by duplex thermodynamics. Since a fully complementary 20-bp duplex in $1\times$ PBS at $25~^{\circ}$C binds nearly irreversibly on MC timescales ($K_{\mathrm{D}}^{0} \ll 1$~pM), we set $K_{\mathrm{D}}^{0} = K_{\mathrm{D,R1}}^{\star}$ (Table~\ref{tab:params}) via internal base-pair mismatches along the 20-nt probe, preserving the full $N = 20$~bp duplex span while placing affinity in the nanomolar regime according to nearest-neighbor thermodynamics~\cite{santalucia1998,santalucia2004}. We adopt the solution-phase association rate scale $k_{\mathrm{on}}^{0} = 10^{6}~\text{M}^{-1}\text{s}^{-1}$~\cite{gao2006}, assuming under (A3) that the slowdown observed on dense probe films~\cite{gao2006} is absent at the probe density considered here, and detailed balance determines $k_{\mathrm{off}}^{0} = k_{\mathrm{on}}^{0}K_{\mathrm{D}}^{0}$.

\begin{figure}[t]
\centering
\includegraphics[width=0.95\columnwidth]{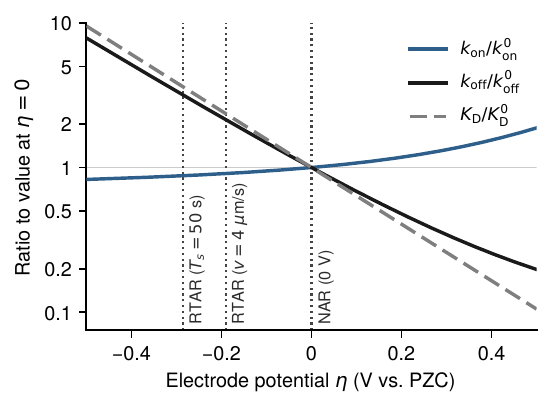}
\caption{Normalized voltage dependence of $k_{\mathrm{on}}$, $k_{\mathrm{off}}$, and $K_{\mathrm{D}}$ from \eqref{eq:kd}, \eqref{eq:kon}, and \eqref{eq:koff} for the 20-nt probe in $1\times$ PBS (Table~\ref{tab:params}). Vertical dotted lines mark NAR ($0$~V) and RTAR in R2 for shorter $T_s$ ($-0.286$~V) and lower $v$ ($-0.191$~V).}
\label{fig:kin}
\end{figure}

\begin{figure*}[t]
    \centering
    \includegraphics[width=\textwidth]{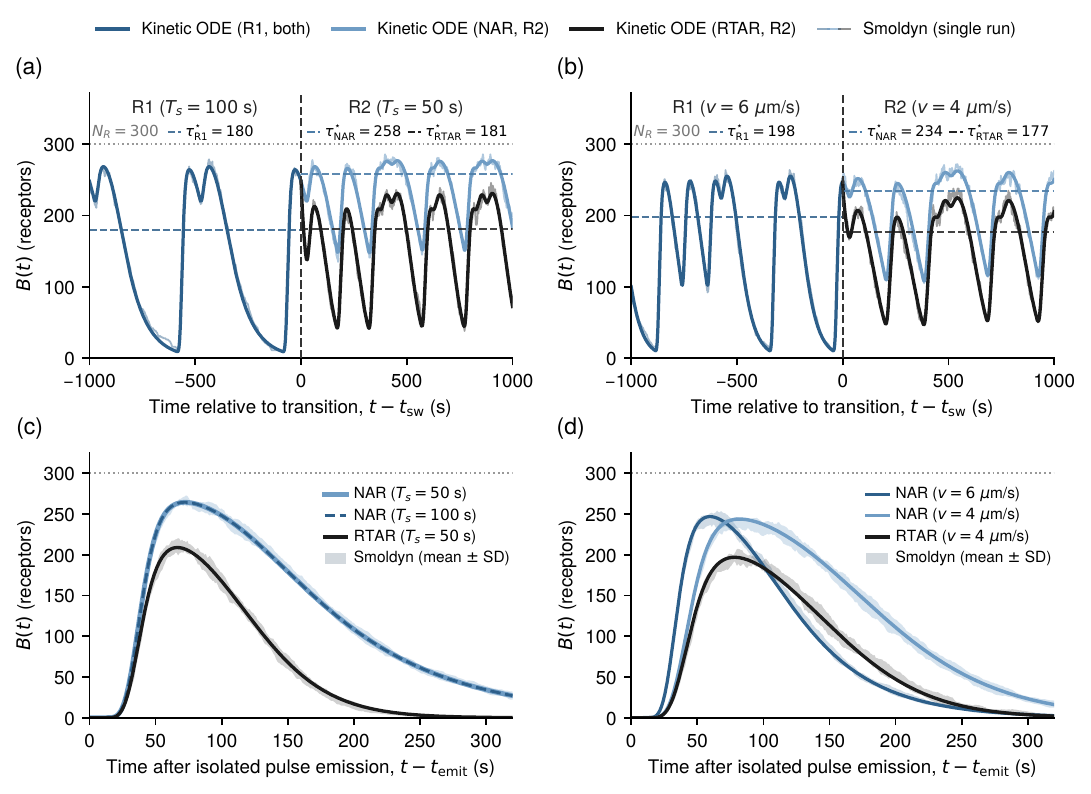}
    \caption{Receptor occupancy $B(t)$ for NAR and RTAR. (a) Shorter-$T_s$ ($100 \to 50$~s, $v = 5~\mu$m/s) and (b) lower-$v$ ($6 \to 4~\mu$m/s, $T_s = 60$~s) analytical trajectories from the kinetic ODE in \eqref{eq:ode} (solid curves) overlaid on the stochastic bound-receptor trajectory of a representative paired Smoldyn run (translucent traces) across $t_{\mathrm{sw}}$, where horizontal dashed lines denote the $\delta = 0$ thresholds $\tau_{\mathrm{R1}}^{\star}$, $\tau_{\mathrm{NAR}}^{\star}$, and $\tau_{\mathrm{RTAR}}^{\star}$. (c), (d) Pulse-aligned responses to ten isolated bit-1 emissions separated by $600$~s for the settings in (a) and (b), showing the kinetic ODE (solid and dashed curves) and the Smoldyn mean $\pm$ standard deviation across the ten pulses (shaded bands).}
    \label{fig:nar_rtar_comparison}
\end{figure*}

An applied potential $\eta$ (versus PZC) divides in series between the probe/MCH film capacitance $C_f$ and the diffuse-layer capacitance $C_d = \varepsilon_w\varepsilon_0/\lambda_{\mathrm{D}}$ ($\lambda_{\mathrm{D}} = 0.76$~nm in $1\times$ PBS), leaving fraction $f$ at the film-electrolyte plane ($z = 0$) and decaying into solution as
\begin{equation}
\varphi(z) = f\,\eta\,e^{-z/\lambda_{\mathrm{D}}}, \qquad f = \frac{C_f}{C_f + C_d}.
\label{eq:f}
\end{equation}
We adopt $C_f = 10~\mu\text{F}\,\text{cm}^{-2}$, consistent with the capacitances measured for MCH and ssDNA/MCH monolayers on gold~\cite{mahadhy2021,campuzano2011}, which gives $f \approx 0.1$. Since most of $\eta$ therefore drops across the film, the potential at the film surface remains comparable to the thermal voltage $k_{\mathrm{B}}T/e$ at the potentials considered here, and the linearized screening in \eqref{eq:f} stays within $5\%$ of the exact nonlinear Gouy-Chapman solution.

We model the bound duplex as an upright rod whose $N$ target phosphates carry the effective Manning-renormalized charge $-f_M e$ (with $f_M$ following the ssDNA counterion-condensation value in~\cite{wongmelosh2010}) and are located at heights $z_m = z_0 + m\ell_{\mathrm{bp}}$, $m = 0,\dots,N-1$. The electrostatic work of bringing these charges into the potential \eqref{eq:f} modifies $K_{\mathrm{D}}$ as
\begin{equation}
\frac{K_{\mathrm{D}}(\eta)}{K_{\mathrm{D}}^{0}} = \exp\!\left(-\frac{f_M e f\eta}{k_{\mathrm{B}}T}\,S\right),
\label{eq:kd}
\end{equation}
where
\begin{equation}
S = \sum_{m=0}^{N-1} e^{-z_m/\lambda_{\mathrm{D}}} = e^{-z_0/\lambda_{\mathrm{D}}}\,\frac{1 - e^{-N\ell_{\mathrm{bp}}/\lambda_{\mathrm{D}}}}{1 - e^{-\ell_{\mathrm{bp}}/\lambda_{\mathrm{D}}}}
\label{eq:S}
\end{equation}
collects the screening factors of the $N$ phosphates. Because $\lambda_{\mathrm{D}}$ spans only about two base-pair rises in $1\times$ PBS, $S$ saturates rapidly with the duplex length ($S \approx 2.1$ for $N = 20$), i.e., only the base pairs closest to the surface experience a substantial electrostatic interaction. Applying $\eta < 0$ repels the anionic target strand and raises $K_{\mathrm{D}}$, whereas $\eta > 0$ lowers $K_{\mathrm{D}}$.

To partition this free-energy shift between binding and unbinding, productive hybridization is modeled as the formation of an $n$-bp nucleus~\cite{porschke1971} at any of the $N - n + 1$ contiguous probe sites, located at heights $z_i = z_0 + i\ell_{\mathrm{nt}}$, $i = 0,\dots,N-n$, where $\ell_{\mathrm{nt}}$ is the nucleotide rise of ssDNA. Averaging the Boltzmann activation factor across these sites gives
\begin{equation}
\frac{k_{\mathrm{on}}(\eta)}{k_{\mathrm{on}}^{0}} = \frac{1}{N - n + 1}\sum_{i=0}^{N-n}\exp\!\left(\frac{n f_M e\,\varphi(z_i)}{k_{\mathrm{B}}T}\right),
\label{eq:kon}
\end{equation}
and the dissociation rate follows from detailed balance as
\begin{equation}
\frac{k_{\mathrm{off}}(\eta)}{k_{\mathrm{off}}^{0}} = \frac{k_{\mathrm{on}}(\eta)}{k_{\mathrm{on}}^{0}}\,\frac{K_{\mathrm{D}}(\eta)}{K_{\mathrm{D}}^{0}}.
\label{eq:koff}
\end{equation}
Because most nucleation sites lie several Debye lengths above the film, where $\varphi(z_i) \approx 0$, target strands can nucleate distally and zipper inward even under negative bias. Thus, $k_{\mathrm{on}}(\eta)$ decreases by only about $10\%$ across our target biases, whereas complete duplex formation brings the proximal phosphates into the double layer, such that the electrostatic penalty in \eqref{eq:kd} acts mainly by increasing $k_{\mathrm{off}}(\eta)$ (Fig.~\ref{fig:kin}).

At $t = t_{\mathrm{sw}}$, RTAR applies the electrode potential realizing $K_{\mathrm{D,R2}}^{\star}$, obtained from \eqref{eq:kd} as
\begin{equation}
\eta_{\mathrm{R2}} = -\frac{k_{\mathrm{B}}T}{f_M e f S}\,\ln\frac{K_{\mathrm{D,R2}}^{\star}}{K_{\mathrm{D,R1}}^{\star}},
\label{eq:eta2}
\end{equation}
which gives $\eta_{\mathrm{R2}} = -0.286$~V for the shorter-$T_s$ scenario and $-0.191$~V for the lower-$v$ scenario (Table~\ref{tab:params}). Note that $C_f$, $f_M$, and $\eta$ enter \eqref{eq:kd} and \eqref{eq:kon} only through the product $f_M f \eta$, which \eqref{eq:eta2} fixes for a given ratio $K_{\mathrm{D,R2}}^{\star}/K_{\mathrm{D,R1}}^{\star}$. Variations in $C_f$ or $f_M$ (e.g., stronger counterion condensation along dsDNA segments) therefore rescale the required potential inversely with $f_M f$, without altering the tuned rate constants or the BER once $K_{\mathrm{D,R2}}^{\star}$ is realized. The implications of these potentials for the stability of the probe monolayer are discussed in Section~\ref{sec:results:disc}.

\section{Performance Evaluation}
\label{sec:results}

\subsection{Particle-Based Simulations}
\label{sec:results:sim}

Three-dimensional particle-based stochastic simulations were carried out in Smoldyn~\cite{andrews2017} with time step $\Delta t = 0.05$~s using the default parameters in Table~\ref{tab:params}. The microfluidic channel walls are modeled as reflective boundaries, while absorbing inlet and outlet boundaries are placed sufficiently far upstream of the transmitter and downstream of the floor electrode such that boundary molecule loss is negligible, matching the unbounded-channel approximation in (A1). A uniform axial flow profile is adopted under (A1). The release count $N_1$ places peak received concentrations within the nanomolar sensitivity range of the DNA receptors, while $N_R = 300$ represents a sparsely functionalized microelectrode where discrete binomial binding fluctuations are appreciable. Because tracking $N_1$ individual molecules across thousands of symbol intervals is computationally prohibitive, each simulated particle represents a coarse-grained packet of $s = 390$ ligands and the association rate is scaled to $s k_{\mathrm{on}}$. This scaling preserves the exact mean occupancy dynamics in \eqref{eq:ode}, and the close agreement with the analytical model shown below confirms that discrete receptor binding noise dominates over scaled local concentration fluctuations. For each scenario, $12$ paired runs of $2000$ symbols ($1000$ in R1 followed by $1000$ in R2) were executed with identical random seeds and bit sequences for NAR and RTAR. The first $50$ symbols of each regime, during which the ISI builds up, are excluded from the BER. This leaves $950$ scored symbols per regime in each run, i.e., $12 \times 950 = 11{,}400$ scored bits per regime for each receiver when the runs are pooled. The bound-receptor count is recorded every $1$~s, so that the same runs can be re-sampled at the delayed sampling instants considered in Section~\ref{sec:results:ber}.

\subsection{Receptor Occupancy Dynamics}
\label{sec:results:occ}

Both scenarios increase the ISI in R2, but through different mechanisms (Table~\ref{tab:params}). Shortening the symbol interval leaves the CIR unchanged and only brings consecutive pulses closer together. Reducing the flow velocity alters the CIR itself, as each pulse arrives later with a broader tail and its residual ligands remain above the electrode for longer. In both cases, the accumulated residual raises the bit-0 level $\hat{c}_0$ and, with it, the matched $K_{\mathrm{D}}^{\star}$. RTAR tracks this shift by applying $\eta_{\mathrm{R2}}$ at $t_{\mathrm{sw}}$, which increases $K_{\mathrm{D}}$ mainly through a twofold to threefold faster unbinding, while $k_{\mathrm{on}}$ remains nearly unchanged. For NAR, the shorter $T_s$ also lowers $T_s k_{\mathrm{off}}$ from $1.2$ to $0.59$, i.e., the mean residence time of a bound ligand, $1/k_{\mathrm{off}}$, now exceeds the symbol interval, whereas RTAR maintains $T_s k_{\mathrm{off}} > 1$ in both scenarios.

Fig.~\ref{fig:nar_rtar_comparison}(a) and (b) show the resulting occupancy $B(t)$ across $t_{\mathrm{sw}}$ for one of the $12$ paired runs. In R1, the two receivers are identical, and the bit-0 and bit-1 responses are clearly separated around $\tau_{\mathrm{R1}}^{\star}$. In R2, the receptors of NAR, still matched to R1, bind the residual ligands during bit-0 intervals and release them slowly, which shifts the occupancy toward the upper end of the receptor range and narrows the margin around $\tau_{\mathrm{NAR}}^{\star}$. In RTAR, the higher $k_{\mathrm{off}}$ releases the excess bound ligands within one symbol interval after $t_{\mathrm{sw}}$ and recenters $B(t)$ around $\tau_{\mathrm{RTAR}}^{\star}$, near the middle of the range. For both receivers, the Smoldyn trajectories follow the kinetic ODE in \eqref{eq:ode}, driven by $c_{\mathrm{RX}}(t)$ from \eqref{eq:crx} (with \eqref{eq:hswitch} across the velocity transition), including the transient at $t_{\mathrm{sw}}$. Averaged over the $12$ runs, the two differ by less than one receptor, and the fluctuations of the individual runs are consistent with the binomial variance.

\begin{figure}[t]
    \centering
    \includegraphics[width=0.95\columnwidth]{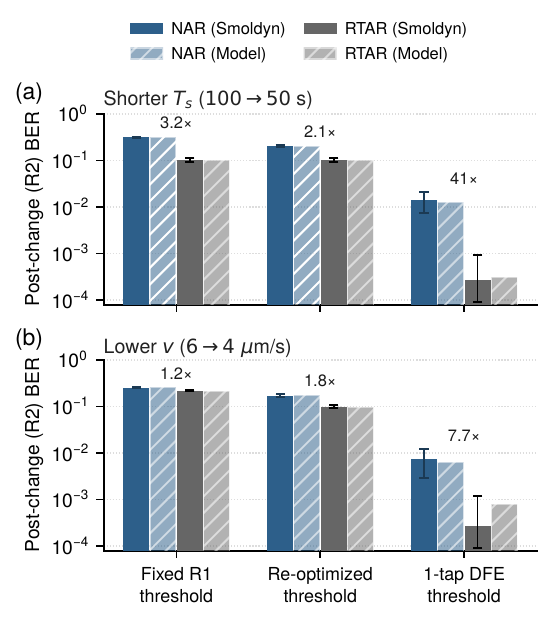}
    \caption{Post-change (R2) BER under end-of-interval sampling ($\delta = 0$) for NAR and RTAR across fixed-threshold, re-optimized-threshold, and decision-directed 1-tap DFE detection in (a) shorter $T_s$ and (b) lower $v$. Solid bars show Smoldyn mean $\pm$ standard deviation ($12$ paired runs, $11{,}400$ scored bits, lower error bars clipped at $0.35\times\text{mean}$ on the log scale) and hatched bars show the analytical model, with labels giving model NAR/RTAR BER ratios.}
    \label{fig:ber_r2}
\end{figure}

\begin{figure*}[t]
    \centering
    \includegraphics[width=0.94\textwidth]{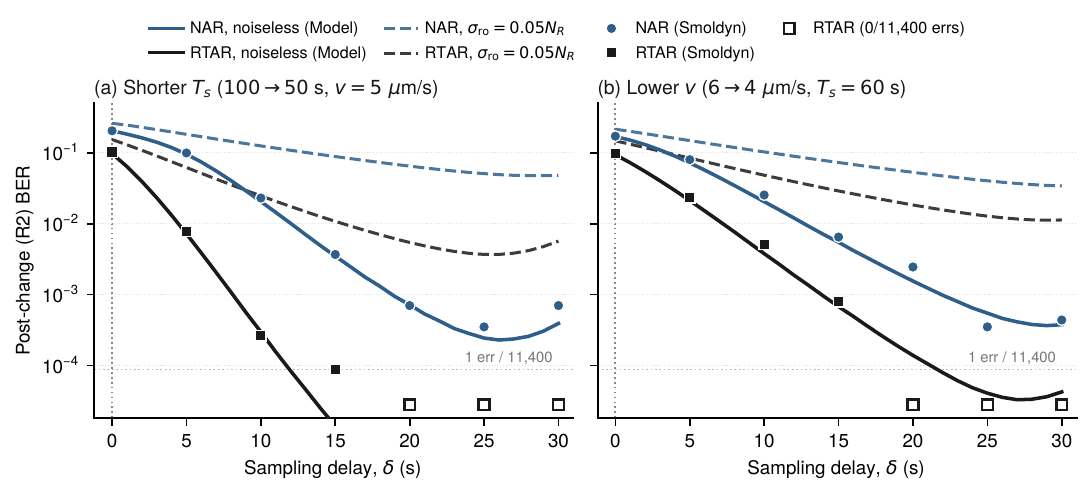}
    \caption{Post-change (R2) memoryless threshold-based detection BER versus sampling delay $\delta$ after the end of the symbol interval $t_{k+1}$ for (a) shorter $T_s$ and (b) lower $v$, with $\tau^{\star}$ re-optimized at each $\delta$. Solid curves and markers denote noiseless receptor counting ($\sigma_{\mathrm{ro}} = 0$) from \eqref{eq:pe_semi} and re-sampled $1$~s Smoldyn traces ($11{,}400$ bits, open squares denote $0$ errors). Dashed curves denote analytical BER under an assumed Gaussian readout noise $\sigma_{\mathrm{ro}} = 0.05 N_R = 15$~receptors.}
    \label{fig:delay}
\end{figure*}

The responses to isolated bit-1 pulses in Fig.~\ref{fig:nar_rtar_comparison}(c) and (d) separate the contribution of the channel from that of the receptors. Under the shorter $T_s$, the pulse response of NAR is unchanged, but its decay now spans more than two symbol intervals. Under the lower $v$, the channel delays and broadens the response of NAR, and its decay likewise extends well beyond one symbol interval. In both scenarios, RTAR responds to the same pulse with a lower peak, owing to its higher $K_{\mathrm{D}}$, and a markedly faster decay, owing to its higher $k_{\mathrm{off}}$, so that each symbol leaves fewer occupied receptors in the intervals that follow.

\subsection{Bit Error Rate Performance}
\label{sec:results:ber}

In the pre-change regime (R1), both receivers achieve error-free detection across all simulation runs, as the analytical BER remains negligible ($< 10^{-6}$) over a wide interval of threshold values. Fig.~\ref{fig:ber_r2} compares the post-change (R2) BER of NAR and RTAR under baseline end-of-interval sampling ($\delta = 0$, $\sigma_{\mathrm{ro}} = 0$). Across all detector configurations, the analytical predictions match the Smoldyn results closely (within $0.007$ in BER for memoryless threshold-based detection and $0.002$ for decision-directed 1-tap DFE). When the nominal pre-change threshold $\tau_{\mathrm{R1}}^{\star}$ is kept fixed after the transition, receptor tuning alone lowers the BER by roughly threefold under shorter $T_s$ (where the post-change optimal threshold of RTAR remains nearly aligned with $\tau_{\mathrm{R1}}^{\star}$), whereas the improvement with a fixed threshold is modest under lower $v$ because the optimal post-change threshold shifts slightly below the error-free R1 threshold range.

When the single threshold is re-optimized for R2, NAR still exhibits high error rates (around $0.20$ and $0.17$ in Fig.~\ref{fig:ber_r2}), whereas RTAR lowers the BER to roughly $0.10$ in both scenarios, cutting the error rate approximately in half across every paired run. Inspecting three-bit histories $(b_{k-2},b_{k-1},b_k)$ explains this $\delta = 0$ performance limit. Because $t_{k+1}$ precedes the post-change occupancy peak while unbinding in NAR is slow, the mean receptor occupancy remaining at the end of a bit-0 interval following a prior bit-1 (such as \texttt{010} or \texttt{110}) exceeds the level reached at the end of an isolated bit-1 interval (\texttt{001}). Under end-of-interval sampling, the conditional mean occupancy ranges of bit-0 and bit-1 therefore overlap in NAR, imposing an irreducible $12.5\%$ noise-free error floor for any receptor count $N_R$. Faster unbinding under RTAR brings the residual \texttt{110} level strictly below the \texttt{001} response, removing this mean-level overlap and eliminating the deterministic error floor.

Supporting end-of-interval detection with 1-tap DFE markedly increases the improvement provided by electrical receptor tuning (Fig.~\ref{fig:ber_r2}). With fixed receptors, decision-directed 1-tap DFE leaves NAR with BERs on the order of $10^{-2}$, as receptor saturation and decision-error propagation restrict equalization performance even when a second feedback tap is introduced. By keeping the receptors away from saturation and shortening the receptor memory such that residual interference originates mainly from the immediately preceding symbol, RTAR with 1-tap DFE reduces the BER into the $10^{-4}$ range (recording only $3$ errors out of $11{,}400$ bits per scenario in Smoldyn), in agreement with the analytical BER reductions of roughly $41$-fold under shorter $T_s$ and nearly eightfold under lower $v$.

Because the post-change pulse responses in Fig.~\ref{fig:nar_rtar_comparison}(c) and (d) peak roughly $20$~s after $t_{k+1}$, Fig.~\ref{fig:delay} evaluates memoryless threshold-based detection across sampling delays $\delta \in [0, 30]$~s with $\tau^{\star}$ re-optimized at each delay (while R1 remains error-free). Delaying sampling toward the occupancy peak allows current-symbol binding to build up before ligands from the next symbol arrive, separating the bit-0 and bit-1 mean occupancy levels of NAR and substantially reducing its error count under noiseless counting. Even under delayed sampling, however, RTAR achieves a lower BER than NAR at every delay across the examined range in both the analytical model and Smoldyn traces, recording zero errors in $11{,}400$ bits at the plotted near-peak delays ($\delta = 20$, $25$, and $30$~s, where NAR still incurs a small number of errors).

The advantage of receptor tuning under peak-aligned sampling becomes particularly clear when transducer readout noise is taken into account (dashed curves in Fig.~\ref{fig:delay}). Even near the response peak, high background occupancy leaves NAR close to saturation and limits the worst-case separation between bit-1 and bit-0 mean bound-receptor counts, whereas RTAR widens this worst-case separation by roughly twofold under shorter $T_s$ and $1.5$-fold under lower $v$. Consequently, under an assumed Gaussian readout noise of $5\%$ of full scale ($\sigma_{\mathrm{ro}} = 0.05 N_R$), delayed sampling alone still leaves NAR with analytical BERs of several percent near the peak ($\delta = 25$~s), whereas RTAR lowers the analytical BER by more than an order of magnitude under shorter $T_s$ and by over threefold under lower $v$. RTAR keeps the lower BER for readout noise levels from $2\%$ to $10\%$ of full scale.

\subsection{Practical Design Considerations}
\label{sec:results:disc}

The scenarios considered here move from a low-ISI to a high-ISI regime. In practice, the channel can change in either direction, between dilute conditions that require a high affinity ($\eta \ge 0$) for sufficient sensitivity and high-ISI conditions that require a lower affinity and faster unbinding ($\eta < 0$) to avoid saturation. Tuning the potential allows a single DNA-functionalized electrode to operate across both conditions without permanently sacrificing its sensitivity to weak signals.

An experimental realization must take two physical constraints into account. First, $\eta$ is defined relative to the PZC, whereas in practice the electrode is biased against a reference electrode. The two scales are offset by the PZC of the interface, which is, e.g., $-0.21$~V versus Ag/AgCl for MCH-coated gold~\cite{watkins2012,rentsch2007}. Second, the potential that can be applied is limited on both sides. At negative potentials, the thiol-bound monolayer is reductively desorbed from gold, reported between $-0.5$~V~\cite{leung2021} and $-0.7$~V~\cite{watkins2023} versus Ag/AgCl. At positive potentials, it is oxidatively desorbed~\cite{leung2021}, and the negatively charged strands are additionally pulled onto the electrode surface~\cite{rant2004,rant2007}. These limits are not fixed. The desorption potential shifts with the chain length of the spacer~\cite{watkins2023}, and the attraction of the strands to the surface weakens with increasing ionic strength~\cite{rant2004}. The capacitance of the spacer film and the ionic strength also set, through $f$ and $S$, the potential required for a given change in $K_{\mathrm{D}}$, so that the operating potentials can be adjusted through the design of the interface.

\section{Conclusion}
\label{sec:conclusion}

In this paper, we investigated a biosensor-based realization of the RTAR architecture using electrically tunable ssDNA receptors (probes) on a gold microelectrode for time-varying MC systems. By coupling advective-diffusive ligand transport with non-equilibrium surface hybridization kinetics and double-layer electrostatics, we derived the receptor dissociation constant that centers the dynamic range on received concentrations, the required electrode potential, and the semi-analytical BER, showing that the electrode potential sets $K_{\mathrm{D}}$ mainly through $k_{\mathrm{off}}$. Through 3D particle-based stochastic simulations under run-time reductions in flow velocity and symbol interval, we validated the analytical model and demonstrated that electrical receptor tuning roughly halves the BER in end-of-interval threshold-based detection, while reducing the BER by up to an order of magnitude when detection is supported by 1-tap decision feedback or by peak-aligned sampling under modeled readout noise. Future work will address blind online estimation of channel and signaling transitions from running receptor occupancy statistics, extension to dense receptor monolayers where surface crowding, local ligand depletion, and voltage-dependent strand conformation become coupled, and experimental validation in microfluidic DNA-sensor testbeds.

\bibliographystyle{IEEEtran}
\bibliography{references}

\end{document}